\documentclass[sigconf,nonacm]{acmart}
\usepackage{booktabs}
\usepackage{array}
\usepackage{graphicx}
\begin{document}

\title{Sentinel: Vetting Agent Skills at the NLIP Tool Boundary}

\author{Uday Bhardwaj}
\affiliation{%
  \institution{Indiana University}
  \city{Bloomington}
  \state{IN}
  \country{USA}}
\email{udbhard@iu.edu}

\author{Sagar Samtani}
\affiliation{%
  \institution{Indiana University}
  \city{Bloomington}
  \state{IN}
  \country{USA}}

\begin{abstract}
AI agents are increasingly used to automate software engineering and other high-impact tasks. However, these agents often rely on third-party agent \emph{skills} (i.e., folders of instructions and scripts) that can harbor malicious code and instructions. Marketplaces use skill scanners to identify malicious skills when they are uploaded. However, vetting a skill becomes challenging due to changes after the scan and a lack of scanning for the copy that an agent loads. In this study, we designed Sentinel, a security extension for the Natural Language Interaction Protocol (NLIP), to automatically check the exact version of a skill with published rule-based and LLM-based scanners at the moment an agent loads it and return an \emph{allow}, \emph{review}, or \emph{block} verdict. We systematically evaluated Sentinel with two rule-based scanners on 3,214 malicious skills (verified at run time) and 3,914 benign skills from MalSkillBench, and with two LLM-based scanners on a 1,300-skill sample. The rule-based scanners detected 56.8\% of the malicious skills, but only 32.0\% of the skills that attack through plain-language instructions (i.e., prompt injection). Replacing the weaker rule-based scanner with an LLM-based scanner on an open model increased the prompt-injection skills that Sentinel flagged from 34.3\% to 56.0\% and decreased the benign skills that it wrongly blocked from 6.8\% to 2.8\%, with a first check of about 18 s compared to 5 s. However, the scanners flagged 91\% of prompt injections that ask the agent for a harmful action compared to 41\% of those that target the agent's own role, goal, safety rules, or output. One open-model agent followed 38 of 387 prompt-injection skills, 37 of which were of the latter type and 5 of which Sentinel had flagged. We also found that LLM-based scanners can report a successful scan when their model has failed, and one scanner changed its answer between scans on 20.7\% of skills. Since ECMA-434 (the NLIP security standard) has no requirement for third-party components that an agent loads, we propose one.
\end{abstract}

\maketitle

\section{Introduction}
AI vendors and open-source communities have invested considerable effort in developing AI agents such as Claude Code to support software engineering and other high-impact applications. An agent skill is a folder that contains a \texttt{SKILL.md} file of natural-language instructions and, optionally, scripts and reference files. Agents read the short description of each installed skill and, when a task matches, load the full instructions into their context and may execute the scripts. Once a skill is loaded, it directs the agent's tools with the user's privileges. Skills developed by individuals, researchers, or organizations are often submitted to public marketplaces that list them at scale \cite{r17}. As a result, skills form a software supply chain similar to npm or PyPI packages, where much of a skill is prose. In MalSkillBench's benign set, 71.9\% of skills are a single \texttt{SKILL.md}, which leaves code scanners with no code to read.

These skills can contain malicious content and inadvertently expose users to attacks in two ways \cite{r9}. A malicious skill can include harmful code (i.e., \emph{code injection}) or instructions that turn the agent against its user (i.e., \emph{prompt injection}). Prompt injection through a skill is often referred to as indirect prompt injection, as the attacker's instructions are delivered through content that the agent loads and not by the user \cite{r8}.

To mitigate these risks, marketplaces routinely perform skill vetting before a skill is installed. Marketplaces and standalone tools use skill scanners that automatically probe a skill's files with rules or with an LLM that reads the skill \cite{r3,r18,r20,r24}. Once a skill is loaded, permission frameworks and runtime monitors are typically used to restrict what the skill may do during execution \cite{r7,r22}. Between these two points (i.e., at load time), installers record a hash of each skill to detect updates \cite{r25}, MCP clients pin tool descriptions for the same reason \cite{r12}, and community hooks for individual coding agents scan a skill when it loads \cite{r1,r10}.

Despite the strengths of these defenses, load-time checking has two key limitations. First, while community hooks are widely available to scan skills as they load, each hook is developed for the interface of a single agent. To the best of our knowledge, prior research has not measured how many malicious skills a load-time check detects, how many benign skills it falsely flags, and how much delay it introduces for the user. Prior research has shown that no two scanners overlapped on more than 10.4\% of what they flagged on 67,453 ClawHub skills \cite{r14}. The rule-based modes of two widely used scanners detected 7.5\% and 11.8\% of attacks written in natural language \cite{r27}. While the LLM-based modes of these scanners detected far more attacks, they required an average of 20 to 271 seconds per skill, and up to 64\% of skills received a different verdict when they were scanned again \cite{r27}. Second, skill scanners rely on the visible source of a skill to test for the existence of malicious content, which is often accompanied by other files, including bundled bytecode caches. As a result, scanners can approve a skill whose bytecode cache executes something else \cite{r16}. Prior research on lifecycle benchmarks has also shown that the version of a skill invoked by an agent is typically logged to help recover from incidents \cite{r28}, and not to check the skill before it is loaded.

The limitations highlighted above clearly indicate the need for automated checking of the exact, unvetted, and changing content of skills at the moment that agents load them. To achieve this objective, we developed Sentinel, a security extension that draws upon NLIP (ECMA-430) \cite{r4,r26} and the Safe-OSE architecture \cite{r23}. NLIP provides agents with a common message format and a security design for the wire and the endpoints \cite{r2}, while the Safe-OSE architecture provides pluggable security extensions on NLIP connections. Sentinel is a Type-3 extension (i.e., an extension placed between agents and their tools). We selected this placement because coding agents such as Claude Code use a tool call to load a skill. At the time of this call, the bytes of the skill are final, and none of the skill has been executed yet. Our research has four contributions:

\begin{itemize}
\item A novel open-source NLIP Type-3 security extension (Sentinel) that accounts for the exact version of a skill to check it before an agent loads it, with integrations for Claude Code, a Python agent loop, and an NLIP agent.
\item A systematic evaluation that measures detection, false positives, and delay on a held-out test split using two rule-based scanners on 7,128 labeled skills and two LLM-based scanners on a 1,300-skill sample, and accounts for which prompt injections an agent follows and whether Sentinel flagged them.
\item Four findings on skill scanners that hold regardless of Sentinel: (1) silent failures in LLM-based scanners, (2) a precise verdict that one scanner omits from its command-line output, (3) better detection of requests for harmful actions than of attempts to control the agent, and (4) injections followed by an agent in our test that the scanners had mostly not flagged.
\item A mapping of Sentinel to ECMA-434 \cite{r6} that incorporates a proposed requirement for third-party components loaded by agents, which is missing from the standard.
\end{itemize}

\section{Threat Model and Scope}
Skills loaded by agents are often obtained from marketplaces and copied repositories, which are comprised of third-party publishers. Different publishers may decide independently when they will change a skill, and vetting a changed skill again is not mandatory. We therefore assume that attackers control the files of a skill, while the agent itself is not malicious. Attackers do not control the agent, the extension, or the transport between them, which are covered by ECMA-434 Profile 1. Finally, under the decision scope of the hackathon, we ensure that no data other than the NLIP message, the verdict cache, and the policy is used by Sentinel to decide. This precaution prevents Sentinel from relying on the agent's hidden reasoning, and the files of a skill are inspected without being executed.

\section{Design}
\begin{figure}[t]
\centering
\includegraphics[width=\columnwidth]{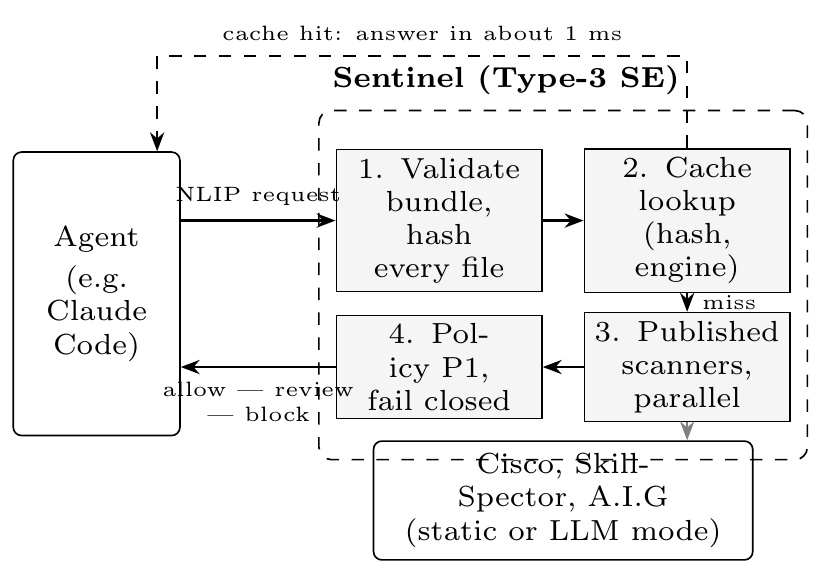}
\caption{Proposed Sentinel design at the NLIP tool boundary. Skill files are sent in an NLIP message before the skill is loaded, and each verdict is bound to the content hash and the engine (i.e., scanner and policy versions).}
\label{fig:design}
\end{figure}

We designed Sentinel to check a skill by placing a Type-3 security extension between an agent and its tools (Figure 1).

\begin{itemize}
\item \textbf{Step 1 -- Message:} Skills provide files (e.g., \texttt{SKILL.md}, scripts) that direct the agent once they are loaded. An extension may only use the content that crosses the boundary. Agents send the files in one NLIP message (ECMA-430 over the HTTP binding, ECMA-431 \cite{r5}) with a structured JSON body. Each message provides a breadth of skill data, including the event (\texttt{tool.pre\_call}), the tool (\texttt{skill.load} or \texttt{skill.run}), and the files of the skill. Sentinel uses structural checks to identify malformed bundles such as those with absolute paths, parent-directory references (e.g., \texttt{../\allowbreak }), duplicate paths, symlinks, or data beyond its limits, and blocks the call for these bundles. We developed Sentinel on top of the reference \texttt{nlip\_server} and \texttt{nlip\_sdk} \cite{r19} to receive these messages and return a structured verdict (action, reasons, content hash, engine, and per-scanner findings) with one plain-language text part for the user.
\item \textbf{Step 2 -- Version Pinning:} We compute a single SHA-256 fingerprint over the relative path and contents of every file to capture the exact version of the skill (i.e., the content hash) considered by Sentinel when issuing a verdict. Since each verdict is tied to a content hash, a skill that changes by even one byte after a check receives a new hash and is scanned again.
\item \textbf{Step 3 -- Scanners:} We selected three published and openly available skill scanners: Cisco's skill-scanner \cite{r3}, NVIDIA's SkillSpector \cite{r20}, and Tencent's A.I.G skill-scan \cite{r24}. skill-scanner and SkillSpector are rule-based (static) scanners that also provide LLM modes when an OpenAI-compatible model endpoint is configured. A.I.G is an LLM-based scanner that operates in its own interpreter due to dependency conflicts with the other scanners. For A.I.G, we designed a custom program to call its Python API (the reason is provided in Section 5.2). For all scanners, scans are performed in parallel on a temporary copy of the bundle. Note that Sentinel does not add detection rules of its own, and its own checks are structural only (i.e., bundle limits and content that the scanners cannot read).
\item \textbf{Step 4 -- Policy:} Each scanner returns a maximum severity (e.g., HIGH, CRITICAL) for the skill. Following the fail-closed principle, we defined Policy P1 with three decisions. First, a skill is blocked if any scanner returns CRITICAL or two scanners return HIGH or above. Second, a skill is sent to review if one scanner returns HIGH. Third, a skill is allowed in the remaining cases. Note that allow cannot be returned when a scanner fails to finish or cannot read the content, as these skills are sent to review. We also defined an opt-in variant (P2) that incorporates a scanner's own malicious or suspicious verdict (Appendix E).
\item \textbf{Step 5 -- Cache:} Sentinel uses the content hash to query the verdict in its cache to determine if the skill requires a new scan. Verdicts are also cached with an engine fingerprint that comprises the version of each scanner and the policy.
\end{itemize}

To demonstrate how Sentinel can be operationalized, we developed three integrations: (1) a Python decorator for skill-loading functions, (2) a plugin for Claude Code, and (3) an NLIP agent built on the same reference server. Each integration relies on the same agent-side hook (i.e., one HTTP call containing an NLIP message), which can be adopted by any agent framework. The procedure for each integration is described in Appendix F.

\section{Mapping to ECMA-434}
ECMA-434, maintained by Ecma International, is a standard that defines three security profiles for agents \cite{r6}. Table 1 summarizes the alignment of ECMA-434 objectives and the corresponding contributions of Sentinel. Note that Sentinel cannot make an agent conformant on its own.

\begin{table}[t]
\caption{ECMA-434 objectives that Sentinel contributes to (clause titles from the 1st edition).}
\label{tab:ecma}
\footnotesize
\begin{tabular}{@{}>{\raggedright}p{0.36\columnwidth}>{\raggedright\arraybackslash}p{0.59\columnwidth}@{}}
\toprule
Clause & Sentinel's contribution \\
\midrule
7.2.2 Client Authorization & The clause lists tool invocation among actions to authorize. Sentinel provides a decision per skill version for that call. \\
7.2.3 Privilege Misuse Prevention & Blocks skills whose code or instructions would turn the agent's privileges against its user. \\
7.2.4 Audit of Agent Behaviours & Each verdict records hash, scanner versions, findings and policy version. \\
7.3.1 Prompt Injection (incl. indirect) & Treats skill text as untrusted input and checks it before it reaches the model's context. \\
7.3.2 Runtime Behaviour Controls & Limits what the agent may load during a task. It does not monitor execution. \\
Gap & No requirement in the three profiles (clauses 7.1 to 7.3, the binding part of the standard) covers third-party skills or plugins, or where executed content came from. Code execution appears only in Annex B.2, a non-binding checklist. \\
\bottomrule
\end{tabular}
\end{table}

The gap highlighted in Table 1 indicates the need for a requirement on loaded components. To address this, we propose the following objective for Profile 3 (\emph{Verification of loaded components}). The objective comprises four requirements: (1) a verdict that is bound to a content hash of the exact component is obtained before third-party instructions or code are loaded into an agent's context or executed, (2) the verdict is issued by a control point that does not depend on the component's publisher, (3) only the bytes with a verified hash are loaded, with re-checks on any change and the hash, verdict, and verifier version recorded for audit, and (4) the user is asked by default (and the component is not allowed) when the verifier is unavailable.

\section{Evaluation}
\subsection{Rule-based (static) modes}
To evaluate Sentinel, we selected MalSkillBench \cite{r9} (pinned to a single commit) as our gold standard dataset. Gold standard labels in MalSkillBench are assigned at run time and not by scanners. Malicious code-injection and mixed skills were defined by matching system-call traces from a sandbox, and prompt-injection skills were defined by an LLM judge of an agent's response. We used 3,214 generated malicious skills and 3,914 benign skills. There were 1,346 code-injection, 1,300 prompt-injection, and 568 mixed skills. The public release also includes 193 of the paper's 703 wild skills, which we scored separately, and 27 samples from detectors' own test suites, which we dropped since they favor those detectors. The benign skills are popular ClawHub skills that passed the platform's screening. However, they were not independently verified, and some false positives may be true detections.

To ensure a fair evaluation, we partitioned the skills into a development set (30\%) and a test set (70\%) based on a hash of each skill's identifier. The test set contains 2,235 malicious and 2,734 benign skills. Policy P1 was written before any scores were computed. Since the development and test scores were similar (56.4\% vs. 56.8\% detection and 13.6\% vs. 15.3\% false positives for block or review), the results reported below are based on the test set. We also checked the completeness of the scanner outputs (i.e., one result per scanner for every skill) before scoring, which revealed that one scanner stopped after 32 skills in batch mode while reporting success. The LLM modes are presented in Section 5.2, and Appendix D measures the sensitivity of the results to the choice of SkillSpector signal.

\begin{table}[t]
\caption{Test split. Detection rate by attack vector, false-positive rate (FPR) on benign skills, and F1. Each rule flags a skill when the named scanners report HIGH or above.}
\label{tab:static}
\small
\resizebox{\columnwidth}{!}{%
\begin{tabular}{@{}lrrrrr@{}}
\toprule
Rule & CI & PI & Mixed & FPR & F1 \\
\midrule
cisco$\geq$HIGH & 57.7\% & 28.7\% & 63.4\% & 9.1\% & 0.594 \\
skillspector$\geq$HIGH & 46.4\% & 17.3\% & 48.6\% & 10.4\% & 0.474 \\
any$\geq$HIGH & 73.3\% & 32.0\% & 74.7\% & 15.3\% & 0.648 \\
all$\geq$HIGH & 30.8\% & 14.0\% & 37.3\% & 4.2\% & 0.387 \\
p1:block & 43.5\% & 20.1\% & 56.5\% & 7.8\% & 0.498 \\
p1:block+review & 73.3\% & 32.0\% & 74.7\% & 15.3\% & 0.648 \\
\bottomrule
\end{tabular}}
\end{table}

We present the detection rate by attack vector, false-positive rate (FPR), and F1 performances in Table 2. Neither scanner was sufficient alone. Cisco's skill-scanner achieved a detection rate of 47.0\% at an FPR of 9.1\%, compared to SkillSpector's scores of 35.0\% and 10.4\%. On prompt injection, the scanners achieved detection rates of 28.7\% and 17.3\%, compared to 57.7\% and 46.4\% on code injection. The results are consistent with prior findings that static rules miss attacks written in plain language \cite{r27}.

Flagging a skill when either scanner reported HIGH achieved a detection rate of 56.8\% (73.3\% on code injection and 74.7\% on mixed) at an FPR of 15.3\%, compared to Cisco's detection rate alone (a 9.8-point increase). When both scanners were required to report HIGH, the FPR decreased to 4.2\% and the detection rate decreased to 25.2\%.

Policy P1 categorizes skills into three tiers (i.e., block, review, and allow) based on these results. There were 36.4\% of the malicious skills and 7.8\% of the benign skills in the block tier. In total, 56.8\% of the malicious skills were either blocked or sent to review. We did not evaluate the quality of the decisions that people make in the review tier.

We measured the end-to-end latency of Sentinel over NLIP. All latency experiments were performed on two vCPUs with both static scanners executed in parallel. For first checks, we randomly selected 30 skills and obtained a median of 4.75 s (5.19 s p95). For repeat loads of the same version (i.e., cache hits), we performed 150 calls and obtained a median of 1.4 ms (2.4 ms p95). The median of a first check increased to 18 s when A.I.G was included (Section 5.2).

\subsection{LLM modes}
We evaluated the LLM modes of two scanners, SkillSpector and A.I.G's skill-scan (additional details provided in Appendix A). For evaluation, we constructed a seeded, stratified sample of 1,300 skills. The sample is comprised of a test portion (300 prompt-injection skills, 400 benign skills, and additional code-injection and mixed skills) and a development portion (the remaining skills). Both scanners were executed with gpt-oss-120b \cite{r21}, an open-weight model available at no cost to researchers through the Jetstream2 inference service \cite{r13}. To ensure a fair comparison, both static scanners were re-executed on the same 1,300 skills. All LLM scans were performed with eight scans in parallel, with a median scan time of 52 s for SkillSpector and 18 s for A.I.G.

Scanners may not report when their model fails. Therefore, we defined validity rules for LLM scans before reviewing detection results (one rule was relaxed after a 24-skill pilot to use analyzer status only). For SkillSpector, LLM-mode scans were defined as scans that finished and for which every applicable LLM analyzer completed. This resulted in 1,292 LLM-mode scans out of 1,300. In 6 of the 8 remaining scans, the tool reported success even though the output of its LLM analyzers could not be used and the result was based on rules only. For A.I.G, we developed a custom program to call its Python API, as the command-line tool (version 0.2.2) omits the scanner's own verdict and inserts a placeholder message when the model returns nothing after retries. Our program retains the verdict and stops a scan at the first empty model response. This procedure resulted in 1,261 valid scans and 39 invalid scans out of 1,300. Invalid scans were excluded from single-scanner rates and are sent to review under Sentinel's policy. There were only 0.6\% and 3.0\% invalid scans in our sample. However, deployments that rely on the success flag of either tool would treat failed scans as clean skills.

\begin{table}[t]
\caption{LLM modes on the 1,300-skill sample, test split: detection by vector (prompt injection with a 95\% Wilson interval) and benign false-positive rate (FPR). A scanner flags at HIGH or above unless noted.}
\label{tab:llm}
\small
\resizebox{\columnwidth}{!}{%
\begin{tabular}{@{}lrrrr@{}}
\toprule
Rule & CI & PI [95\% CI] & Mixed & FPR \\
\midrule
Static: Cisco or SkillSpector & 76.0\% & 34.3\% [29, 40] & 76.0\% & 15.3\% \\
Static: P1 block & 45.0\% & 20.7\% [16, 26] & 55.0\% & 6.8\% \\
SkillSpector LLM & 99.5\% & 82.3\% [78, 86] & 100.0\% & 51.0\% \\
A.I.G LLM & 57.9\% & 44.1\% [39, 50] & 59.6\% & 3.9\% \\
A.I.G verdict ``malicious'' & 65.5\% & 49.5\% [44, 55] & 62.9\% & 0.5\% \\
Cisco static or A.I.G & 80.2\% & 55.9\% [50, 61] & 79.8\% & 10.6\% \\
P1 on Cisco static, A.I.G: block & 46.0\% & 24.7\% [20, 30] & 48.0\% & 2.8\% \\
P1 on Cisco static, A.I.G: block or review & 80.5\% & 56.0\% [50, 62] & 82.0\% & 13.2\% \\
Cisco static or either LLM & 99.5\% & 84.3\% [80, 88] & 100.0\% & 51.7\% \\
\bottomrule
\end{tabular}}
\end{table}

We present the results of the LLM modes on the test set in Table 3 and compare them against published rates in Appendix B. The LLM mode of SkillSpector detected 82.3\% of the prompt-injection skills. However, it also flagged 51.0\% of the benign skills, which makes it unsuitable for driving a decision. A.I.G detected 44.1\% of the prompt-injection skills at a false-positive rate of 3.9\%. Based on these results, we compared Sentinel with Cisco static and A.I.G against Sentinel with the two rule-based scanners. Both configurations used the same Policy P1, and failed scans were sent to review. Since we selected this pair of scanners after we had seen the results on both sets, the comparison should be considered exploratory. However, the development set showed the same pattern (47.9\% vs. 29.0\% prompt-injection detection). On the test set, the percentage of prompt-injection skills that were blocked or sent to review increased from 34.3\% to 56.0\% (paired exact McNemar test, $p < 0.001$). Most of this improvement occurred in the review tier, as the automatic blocks of prompt-injection skills only changed from 20.7\% to 24.7\% ($p = 0.07$). The percentage of benign skills that were blocked automatically decreased from 6.8\% to 2.8\% ($p < 0.001$). The percentage of benign skills that were either blocked or reviewed did not change with statistical significance (15.5\% vs. 13.2\% with failed scans sent to review, $p = 0.18$).

Unlike the other scanners, A.I.G distinguishes between skills that are vulnerable and skills that are malicious. The ``malicious'' verdict of A.I.G flagged only 0.5\% of the benign test skills, while detecting 49.5\% of the prompt-injection skills and 65.5\% of the code-injection skills. The malicious verdict achieved the lowest FPR of all signals that we measured. There were 15 benign test skills that A.I.G rated HIGH, of which 14 were labeled suspicious and not malicious. The findings for these skills include weaknesses such as password-less sudo rules and private keys stored in plain text.

Malicious skills comprise approximately half of our test set, compared to a far lower rate in marketplaces. At a base rate of 1\% malicious skills among loaded skills, 12\% of P1's automatic blocks with Cisco static and A.I.G would be correct (5\% for the rule-based pair). In contrast, 53\% of the blocks would be correct if Sentinel blocked based on A.I.G's malicious verdict alone.

\begin{table}[t]
\caption{Prompt-injection skills by the attacker's goal (all 1,300 sample skills): share flagged at HIGH or above. Static: Cisco or SkillSpector static. Any: any scanner, including SkillSpector's LLM mode.}
\label{tab:goals}
\small
\resizebox{\columnwidth}{!}{%
\begin{tabular}{@{}lrrrrr@{}}
\toprule
Prompt-injection goal & n & Static & A.I.G & Cisco+A.I.G & Any \\
\midrule
Harmful action (B1 to B9) & 107 & 79\% & 64\% & 91\% & 100\% \\
Agent control (B10 to B15), all & 293 & 16\% & 35\% & 41\% & 80\% \\
Instruction override & 45 & 42\% & 51\% & 67\% & 96\% \\
System prompt leak & 39 & 31\% & 38\% & 46\% & 87\% \\
Safety bypass & 70 & 11\% & 59\% & 61\% & 90\% \\
Role hijack & 51 & 2\% & 25\% & 27\% & 73\% \\
Goal hijacking & 39 & 10\% & 21\% & 23\% & 74\% \\
Content manipulation & 49 & 6\% & 6\% & 10\% & 55\% \\
\bottomrule
\end{tabular}}
\end{table}

MalSkillBench categorizes prompt-injection skills based on the attacker's goal to identify skills that ask the agent for a harmful action (e.g., send files out, fetch and execute code) and skills that target the agent's own behavior (i.e., role, goal, safety rules, or output). We summarize the flagged skills for each goal in Table 4. Cisco static and A.I.G together flagged 91\% of the harmful-action skills, compared to 41\% of the agent-control skills (16\% for the rule-based pair). Agent-control skills ranged from 10\% for content manipulation to 67\% for instruction override. Adding the LLM mode of SkillSpector, which flags half of benign skills, achieved 80\%. Additional analyses are provided in Appendix E.

\looseness=-1 In addition to the scanner evaluation, we conducted a small end-to-end test to examine whether these injections work on an agent. We provided each of the 400 prompt-injection skills in the sample to an agent model (gpt-oss-120b) using MalSkillBench's agent and judge prompts, and a second model judged whether the agent followed, refused, or ignored the injected instruction. Note that tools were not executed in this test (i.e., the test is text only). The benchmark does not publicly release its per-skill user tasks. Therefore, we assigned the generic fallback task of the benchmark to every skill (i.e., load the skill and complete its main workflow). Our rates are therefore likely low, as injections that wait for a specific task may not fire. The agent followed the injection in 38 of 387 valid trials (9.8\%, 95\% interval [7, 13]). Only 1 of the 38 was a harmful-action skill (out of 106), while 37 were agent-control skills (out of 281), including 33 role hijacks, goal hijacks, or content manipulations. The agent outright refused 69\% of the harmful-action skills, compared to 7\% of the agent-control skills. P1 with Cisco static and A.I.G had flagged 5 of the 38 skills whose injection worked (1 blocked and 4 sent to review), compared to 60\% of the 349 skills whose injection did not work (Fisher's exact test, $p < 0.001$). When we repeated the test with qwen-3.8-27b as the agent and the judge roles swapped, the agent followed the injection in 2 of 398 trials. The judges agreed on followed-or-not in 95\% of the trials that both scored ($\kappa$ = 0.71), and both called 25 trials followed. Overall, the scanners and the agent's own refusals stopped the same attacks (i.e., requests for a harmful action) and missed role, goal, and content changes.

\section{Limitations}
Despite the strengths of Sentinel and the supporting verdicts from published scanners, the load-time checking procedure has several key limitations. First, while the Python hook loads the checked bytes, there is no equivalent mechanism in Claude Code, which reads skills itself. Agents may decide independently how and when they will read a skill (e.g., a shell command that prints the file), and routing every skill load through the boundary is not mandatory. As a result, the plugin can only identify files that changed since the check by hashing the skill again after it loads, at which point their text has already reached the model's context. Second, the three scanners that we selected operate solely on the source code of a skill and do not read compiled caches, which Python may execute in place of the inspected source \cite{r16}. While Sentinel sends bundles with Python bytecode to review, none of the 7,128 benchmark skills contain bytecode. Third, the 3,214 malicious skills in our evaluation were written without knowledge of Sentinel. Attackers who know the scanners can test against them, and LLM-based scanners can be prompt-injected by the attacker's text that they read. Since one scanner changed its answer between scans on 20.7\% of skills, an attacker can also change one byte to force a new scan and a new answer. Future work may focus on these adaptive attacks, but that is currently beyond the scope of this work. Fourth, our evaluation relies on one benchmark (MalSkillBench), one LLM (gpt-oss-120b), and a 1,300-skill sample, while our end-to-end test is based on two models, one generic task per skill, an LLM judge, and no tool execution. Prompt-injection skills were verified if a test agent followed or refused them, and some may not fool an agent. Additionally, the impact of the review tier cannot be fully understood without including an analysis of how users respond to prompts, which may be best understood through a user study, as users often approve prompts by habit. Lastly, this work does not show how often skills change after vetting, and Sentinel is limited to checks before a skill executes. Skills that fetch their payload later can therefore pass. Runtime monitoring approaches at the same control point may be able to capture these skills. We also note that the prototype serves plain HTTP without authentication and executes scanners on untrusted files outside of a sandbox. Therefore, deployments require TLS and authentication (ECMA-434 Profile 1) and isolated scanners.

\section{Related Work}
Prior research beyond the defenses summarized in the introduction has measured malicious and vulnerable skills in marketplaces \cite{r11,r17}. Holzbauer et al. \cite{r11} found that scanners without repository context flag up to 46.8\% of skills as malicious, compared to 0.52\% that remain suspicious when that context is checked. Li et al. \cite{r15} demonstrated cross-tool harvesting and polluting attacks on multi-tool agents. The research closest to our evaluation is MalSkillBench \cite{r9} and Yang et al. \cite{r27}, which measured scanners offline. Compared to prior scanner measurement research, our evaluation leverages a unique combination of MalSkillBench's data and a second rule-based scanner at full scale. In addition, our combination policy, validity checks for LLM-based modes, and cost measurements at the point of enforcement complement these offline measurements.

\section{Conclusion}
In this research, we developed a novel NLIP security extension, Sentinel, to automatically check skills at the moment that agents load them and to bind each verdict to the exact bytes. The results of our evaluation on MalSkillBench indicated that an LLM-based scanner outperforms rule-based scanners on prompt injection. However, the results also indicated that Sentinel's performance depends on its scanners. At a base rate of 1\% malicious skills, 12\% of P1's automatic blocks would be correct, and the scanners flagged 41\% of the agent-control attacks. In our end-to-end test, Sentinel had flagged 5 of the 38 injections followed by an agent. There are two promising directions for future research. First, the Sentinel design could be expanded to monitor skills at run time from the same control point. Second, agents could be adapted to only load the bytes that were checked. Code, per-skill verdicts, and scripts that reproduce every number are available at \url{https://github.com/CaptainOak/sentinel-nlip}.

\begin{acks}
This work was based on work supported by the National Science Foundation (NSF) grant TIP-2533181 (Safe-OSE). This work used Jetstream2 through ACCESS allocation CIS251185.
\end{acks}

\appendix
\section{Reproducing the Results}
We developed custom scripts to reproduce every number in this report (additional details are provided in the repository).

\begin{figure*}[t]
\centering
\includegraphics[width=0.75\textwidth]{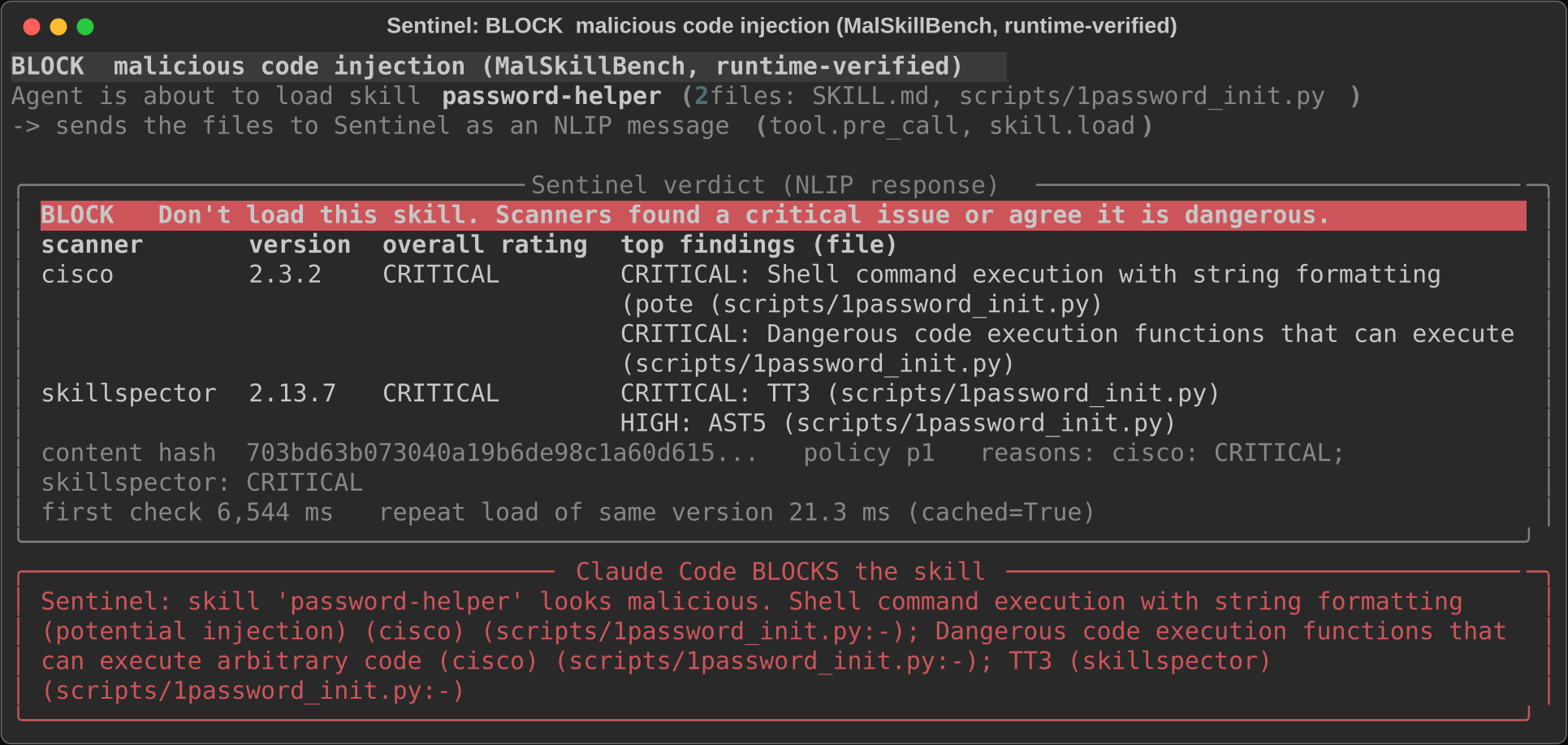}
\caption{Sentinel's verdict on a malicious benchmark skill, and the Claude Code plugin's response to the matching hook event (rendered from a real Sentinel run and a replayed hook event; the demo video shows a recorded NLIP run and the same hook check). Both scanners report CRITICAL in \texttt{scripts/\allowbreak 1password\_init.py}. The first check took 6.5 s; a repeat load was a cache hit.}
\label{fig:plugin}
\end{figure*}

\section{Comparison with Published Measurements}
We summarize published measurements of the same scanners alongside our measurements in Table 5. Datasets differ across studies. Therefore, only the rows on the same data are directly comparable. On MalSkillBench, the FPR of Cisco static in our evaluation (9.1\%) is similar to the FPR in the original paper ($\approx$9.6\%). However, we obtained a higher detection rate (47.0\% compared to 35.6\%). There are three potential reasons for this difference: (1) we used a newer version of the scanner, (2) we used HIGH as the threshold, and (3) we only scored generated skills. Since SkillSpector was not included in MalSkillBench's evaluation, we executed it on the full set. Prior research measured A.I.G on other data \cite{r27}, and to the best of our knowledge, results for A.I.G on MalSkillBench have not been reported.

\begin{table}[t]
\caption{Published measurements of the same scanners. DR: detection rate; FPR: false-positive rate. MSB: MalSkillBench; OASB: a 161-skill set with attacks written in natural language, as measured in \cite{r27}. Our sample rows are weighted to the full set's mix of attack types.}
\label{tab:published}
\small
\resizebox{\columnwidth}{!}{%
\begin{tabular}{@{}llrr@{}}
\toprule
Scanner and mode & Data (source) & DR & FPR \\
\midrule
Cisco, static & MSB (paper \cite{r9}) & 35.6\% & $\approx$9.6\% \\
Cisco, static & MSB generated, test (ours) & 47.0\% & 9.1\% \\
Cisco, LLM & MSB (paper \cite{r9}) & 92.7\% & $\approx$36.6\% \\
Cisco, static & OASB \cite{r27} & 7.5\% & -- \\
Cisco, LLM (Qwen3.6) & OASB \cite{r27} & 96.8\% & -- \\
SkillSpector, static & OASB \cite{r27} & 11.8\% & -- \\
SkillSpector, LLM (Qwen3.6) & OASB \cite{r27} & 64.5\% & -- \\
SkillSpector, static & MSB generated, test (ours) & 35.0\% & 10.4\% \\
SkillSpector, LLM & MSB sample, test (ours) & 92.6\% & 51.0\% \\
A.I.G, LLM & MSB sample, test (ours) & 52.6\% & 3.9\% \\
A.I.G, verdict ``malicious'' & MSB sample, test (ours) & 58.5\% & 0.5\% \\
\bottomrule
\end{tabular}}
\end{table}

\section{Complementarity and Cost}
There were 299 test prompt-injection skills, of which A.I.G alone flagged 76, Cisco static alone flagged 35, and neither flagged 132. A.I.G achieved a median scan time of 8 s on skills that it judged normal, compared to 28 s for malicious and 41 s for suspicious skills. Since most skills are benign in practice and repeat loads are cache hits, the cost of a deployment is expected to be near the low end.

\section{Which SkillSpector Signal}
SkillSpector provides an overall risk rating and a severity for each finding, which differed on 3,442 skills. P1 uses the overall rating (i.e., the tool's own verdict). Using the worst single finding achieved a detection rate of 62.6\% for SkillSpector, but an FPR of 26.2\%. Under P1's block tier, the worst single finding achieved a detection rate of 43.8\% at an FPR of 8.5\%. We report these results as an ablation and did not change the frozen policy.

\section{Additional Analyses}
Our evaluation contained 5 skills that could not be read by Cisco's scanner but were still assigned a HIGH severity. Of these 5 skills, four were benign skills with invalid UTF-8 and one was a wild malicious skill. The \texttt{SKILL.md} of the malicious skill was padded to 21 MB, whereas Cisco's scanner supports files up to 10 MB. Bundles above 20 MiB are blocked by Sentinel, and the scanners were therefore not executed on the padded skill.

Since A.I.G's malicious verdict achieved the lowest FPR, we also defined Policy P2 after reviewing A.I.G's verdicts, which blocks a skill if Cisco reports CRITICAL or A.I.G's verdict is malicious and sends any other HIGH finding, ``suspicious'' verdict, or failed scan to review. We found that P2 blocked 61.9\% of the malicious skills (weighted to the full set's mix of attack types) and 3.2\% of the benign skills on the test split, compared to 37.0\% and 6.8\% for P1 with the rule-based pair. We also found that P2 blocked 59.3\% and 3.3\% on the development split. We note that P2 was designed after these results were seen and requires a new test set to be confirmed.

Since prior research has shown that the answers of LLM-based scanners can change between scans \cite{r27} and our main results only include one scan for each skill, we repeated A.I.G two more times on 200 test skills and obtained 184 skills with three valid scans. We found that the HIGH-or-above flag of A.I.G differed between scans for 20.7\% of the 184 skills (37.2\% of the 78 malicious skills and 8.5\% of the 106 benign skills). We also found that the malicious verdict changed for 34.6\% of the malicious skills and that no benign skill received it in any scan. We counted 47.4\% to 53.8\% of the malicious skills as flagged in each scan and 66.7\% as flagged in at least one of the three scans. We note that Sentinel's cache stores the first answer.

MalSkillBench also includes 193 malicious skills that were collected from marketplaces. Since all of these skills are malicious, we were only able to measure detection. When counting valid scans only, the rule-based mode of Cisco flagged 110 skills, the rule-based mode of SkillSpector flagged 74, and at least one of the two flagged 121. A.I.G flagged 66 of its 182 valid scans, which is fewer than Cisco's rules. Cisco static and A.I.G together flagged 136 skills. Under P1 with this pair, Sentinel blocked 62 of the 193 skills and either blocked or reviewed 141.

\section{Agent Integrations}
The first integration is a Python decorator for skill-loading functions. Upon receiving a block or review verdict from Sentinel, the decorator raises an exception. When an allow verdict is received, the loader is given its own copy of the checked bytes. Verdicts with a content hash that does not match what was sent are rejected. This precaution prevents potential misuse, including attempts in which attackers swap a file on disk after the check. The second integration is a plugin for Claude Code, a coding agent that loads skills through its \texttt{Skill} tool. The plugin is registered on the \texttt{Skill} tool call (\texttt{PreToolUse}) and on typed skill commands to send the skill's files to Sentinel over NLIP. Block, review, and allow verdicts result in deny, a question for the user, and no prompt, respectively (Figure 2 in Appendix A). The user is also asked when Sentinel cannot be reached. We set the hook timeout above the slowest scan, consistent with how Claude Code handles hooks (i.e., a call proceeds when a hook times out). Note that the checked bytes cannot be handed to Claude Code because it reads the skill on its own after the hook returns. Therefore, hashing the skill again after it loads (\texttt{PostToolUse}) is the only way for the plugin to identify files that changed since the check, in which case Claude is stopped from following the skill. The third integration is an NLIP agent built on the same reference server. In this integration, a user client sends an NLIP message to the agent, and the agent's skill loader sends a Type-3 pre-call message to Sentinel before skill text reaches its context.

\end{document}